\documentclass[conference]{IEEEtran}
\IEEEoverridecommandlockouts
\usepackage{cite}
\usepackage{amsmath,amssymb,amsfonts}
\usepackage{algorithmic}
\usepackage{graphicx}
\usepackage{textcomp}
\usepackage{xcolor}
\usepackage{cancel}
\usepackage{hyperref}
\usepackage{mathtools}
\usepackage{booktabs}
\usepackage{multirow}
\usepackage{subfigure}
\usepackage{bm}

\def\BibTeX{{\rm B\kern-.05em{\sc i\kern-.025em b}\kern-.08em
    T\kern-.1667em\lower.7ex\hbox{E}\kern-.125emX}}

\usepackage{colortbl}

\begin{document}

% \title{Conference Paper Title*\\

% \title{TightQiamese}
% \title{Local Cost Observable Circuits for Quantum Siamese Learning}
\title{Local Cost Observable Circuits for Loss Signal Supervision in Quantum Siamese Networks}

% \author{\IEEEauthorblockN{Anonymous Authors}}
% \author{\IEEEauthorblockN{Soham Pawar}
% \IEEEauthorblockA{\textit{Qimaya} \\
% \textit{IIIT Bangalore}\\
% \and
% \IEEEauthorblockN{Parthsarathi Samanta}
% \IEEEauthorblockA{\textit{Qimaya} \\
% \textit{IIIT Bangalore}\\
% \and
% \IEEEauthorblockN{Aryan Sujay}
% \IEEEauthorblockA{\textit{Qimaya} \\
% \textit{IIIT Bangalore}\\
% \and
% \IEEEauthorblockN{Ved Savjani}
% \IEEEauthorblockA{\textit{Qimaya} \\
% \textit{IIIT Bangalore}\\
% \and
% \IEEEauthorblockN{Madhav Patil}
% \IEEEauthorblockA{\textit{Qimaya} \\
% \textit{IIIT Bangalore}\\
% \and
% \IEEEauthorblockN{Aryan Bansal}
% \IEEEauthorblockA{\textit{Qimaya} \\
% \textit{IIIT Bangalore}\\

\author{
  \IEEEauthorblockN{
    Soham Pawar, Madhav Patil, Parthsarathi Samanta, Aryan Sujay, Abhirath Adamane, Ved Savjani, Aryan Bansal
  }
  \IEEEauthorblockA{
    \textit{Qimaya, IIIT Bangalore}\\
    Bengaluru, India\\
    \{soham.pawar127, Madhav.Patil, parthsarathi.samanta, Aryan.Sujay, Abhirath.Adamane, Ved.Savjani, Aryan.Bansal\}@iiitb.ac.in
  }
}

\maketitle

\begin{abstract}

Quantum siamese networks provide a parameter-efficient way to learn pairwise similarity, but switch-multiplexed designs trained only with final global measurements can lose useful VQC-dependent signal or rely on post-quantum classical heads. We propose a local-cost-supervised quantum siamese architecture. The method introduces switch-controlled local observable blocks for intermediate quantum embeddings distance/overlap supervision and a weighted aggregation circuit that estimates a combined local-global cost term using a single circuit run. This would otherwise have required multiple circuit runs for each of the local cost terms as the state of the circuit collapses after each measurement for the local cost terms. On the BindingDB drug-protein interaction benchmark using the Gao/BridgeDPI split, our method improves unseen-protein generalization without a post-quantum classical head, achieving 89.99 ACC and 94.54 AUROC as compared to 87.71 ACC and 93.11 AUROC for the best Qiamese with post-quantum classical head baseline. We also conduct testing on the PneumoniaMNIST dataset and achieve best metrics of 86.80 ACC and 90.24 AUROC. The results suggest that local observable supervision can improve trainability and reduce dependence on classical post-processing in quantum siamese models.

\end{abstract}


% \vspace{-0.25cm}
\section{Introduction}
Siamese networks learn pairwise similarity metrics and underpin a wide range of tasks including molecular interaction prediction, few-shot image classification, biomedical signal classification, self-supervised contrastive learning methods, signature verification, anomaly detection, etc. Quantum-hybrid siamese architectures offer parameter-efficient alternatives to classical siamese networks, leveraging variational quantum circuits (VQCs) to encode similarity in quantum feature space. The switch-multiplexed quantum siamese design~\cite{qiamese-paper} demonstrated that a single quantum circuit can process paired inputs simultaneously by encoding both channels in superposition, achieving competitive drug-protein interaction (DPI) prediction with significantly fewer trainable parameters than classical counterparts.

% Siamese networks learn pairwise similarity metrics and underpin a wide range of tasks including molecular interaction prediction, few-shot image classification~\cite{q_fewshot_img_class}, biomedical signal classification~\cite{qiamese-paper, quantum_multimodal_cl, fusion_ssl_vqc}, self-supervised contrastive learning methods~\cite{qml_contrastive_learning, fusion_ssl_vqc, multipos_sample_qcl, quantum_multimodal_cl, qsea, quantum_ssl}, few-shot image classification~\cite{q_fewshot_img_class}, signature verification, anomaly detection, etc. Quantum-hybrid siamese architectures offer parameter-efficient alternatives to classical siamese networks, leveraging variational quantum circuits (VQCs) to encode similarity in quantum feature space. The switch-multiplexed quantum siamese design~\cite{qiamese-paper} demonstrated that a single quantum circuit can process paired inputs simultaneously by encoding both channels in superposition, achieving competitive drug-protein interaction (DPI) prediction with significantly fewer trainable parameters than classical counterparts.

A core motivation for quantum siamese architectures is removing dependence on post-quantum classical processing. However, hybrid quantum-classical models commonly employ post-quantum classical networks to map quantum measurement outcomes to task-specific predictions~\cite{qiamese-paper, pennylane-transfer-learning}. In this design, the classical parameters receive significantly stronger gradient signals than quantum parameters, raising the question of whether the quantum circuit is genuinely contributing to learned representations. 
% This introduces a gradient hierarchy in which classical parameters receive significantly stronger gradient signals than quantum parameters, raising the question of whether the quantum circuit is genuinely contributing to learned representations~\cite{cerezo2021cost}. 
A natural solution is local cost supervision, where intermediate circuit outputs contribute to the training loss. In the case of switch-multiplexed siamese circuits, these intermediate circuit outputs are the overlap between the quantum embeddings in the data channels at this intermediate point. However, naive local cost measurement would require multiple circuit runs to form the loss signal. This is because naive measurement at this intermediate point would collapse the system and destroy quantum information. To address this, we propose the following contributions:

\begin{itemize}
    \item \textbf{Local cost observable circuit:} A novel measurement circuit extracting $\text{Re}(\langle A_k|\mathcal{O}_k|B_k\rangle)$ at the required intermediate points after different VQC block depths with minimal gate overhead, avoiding multi-controlled VQC blocks.
    
    \item \textbf{Weighted cost aggregation circuit:} A single-pass evaluation of all local and global cost terms via controlled-$RY$ preparation on the switch wire, eliminating multiple separate circuit runs required by naive approaches for each of the required local cost terms.
\end{itemize}

While evaluated on drug-protein interaction prediction using the \textbf{BindingDB} dataset~\cite{bridgeDPI} with the Gao et al. split and the \textbf{PneumoniaMNIST} datasets, our work is a general quantum siamese framework applicable to any paired similarity task. The circuit contributions are independent of the application domain and compatible with any classical encoder architecture. Throughout this paper, we follow the qubit numbering convention where the most significant bit (MSB) position in the statevector corresponds to the last ancilla wire in the circuit. As we go from bottom to top in the quantum circuit, the corresponding wire position moves from left to right, or MSB to LSB (least significant bit) in the statevector of the system.

\section{Datasets}
\subsection{BindingDB}
The \textbf{BindingDB} dataset can be accessed at https://www.bindingdb.org/, and the Gao’s version of BindingDB can be downloaded from https://github.com/IBM/InterpretableDTIP. On this basis, the data having IC50 value is selected. This is converted into a binary class; $1$ for interactions (IC50 $<$ 100 nM), $0$ for no interactions (IC50 $>$ 10,000 nM) to construct a binary classification dataset. We use this dataset as has been done in the BridgeDPI~\cite{bridgeDPI} work on Drug-Protein interactions.

\subsection{MedMNIST}
\textbf{PneumoniaMNIST}~\cite{medmnist} is a binary medical image classification dataset derived from pediatric chest X-ray images, containing 4,708 training, 524 validation, and 624 test samples. Images are resized to 224$\times$224 for compatibility with the frozen ResNet50 encoder pretrained on ImageNet. We construct siamese pairs with equal positive (same class) and negative (different class) ratios, yielding a 5,000 training, 1,000 validation, and 1,000 test pairs dataset, and a 20,000 training, 4,000 validation, and 4,000 test pairs dataset for the standard depth study (4B, 6L). Here, the notation represents $4$ VQC blocks with $6$ layers each.

\section{Model Design}
\subsection{Full Training}
We train the hybrid model considering all the weights as trainable, for both the classical encoder and the quantum circuit. First, we use the classical encoders of the BridgeDPI model to generate feature embeddings for the input protein sequences and drug molecules. These classical embeddings are passed on, to our proposed circuit. In this paper, we do not include the description of the classical encoders, but the readers can find the description in the BridgeDPI work~\cite{bridgeDPI}.

\subsection{Transfer Learning}
We also train the hybrid models in the transfer learning setting. Transfer learning is a well-established technique for training artificial neural networks, which is also being explored widely in the hybrid quantum-classical setting~\cite{pennylane-transfer-learning}. In our implementation, the weights of the classical encoders are frozen and embeddings for the inputs are obtained. These embeddings are then given as input to our proposed circuit, either directly or through a shallow trainable network which reduces the dimension of the said classical embeddings. To summarise, the hybrid model design follows the \textbf{CQ} arrangement described in~\cite{pennylane-transfer-learning}.

\section{Circuit Design}
\subsection{Data Encoding}
Classical data can be encoded in a quantum circuit using multiple methods. Some of the most common methods are angle encoding, amplitude encoding, approximate amplitude encoding, etc. Multiple works~\cite{comparing_quantum_encoding_techniques, bench_encoding_qml} explore and test these data encoding methods on classical datasets. We choose to primarily use the angular encoding method. The classical embeddings from the encoder is normalised and then multiplied by \textbf{$\pi$} to encode the classical embeddings using the \textbf{RY} rotation gates.

\begin{figure}[h]
    \centering
    % \vspace{-2mm}
    \subfigure[]{\includegraphics[width=0.49\linewidth]{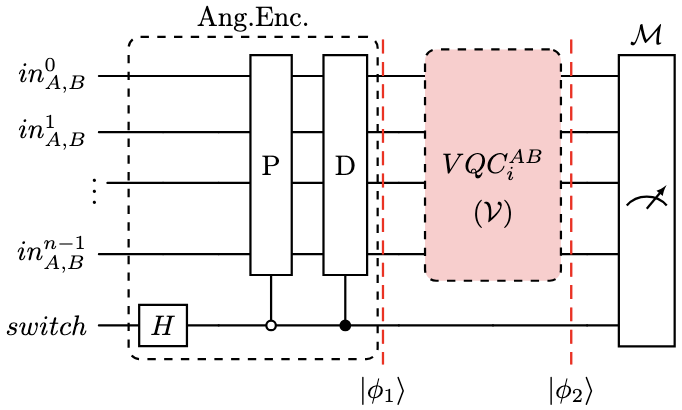}}
    \subfigure[]{\includegraphics[width=0.49\linewidth]{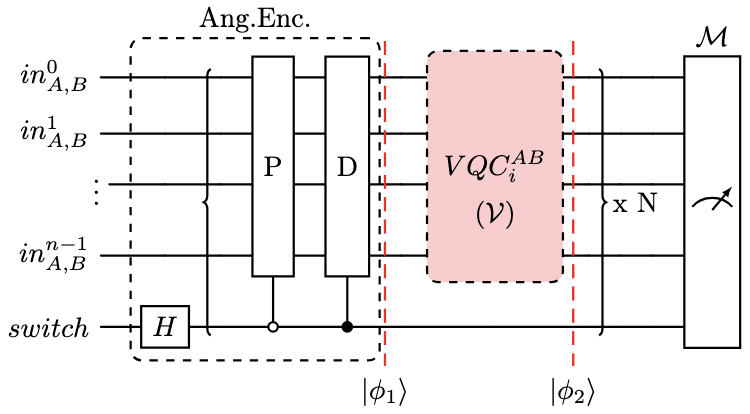}}
    % \vspace{-2mm}
    % \caption{Simplest variation of the proposed Quantum Siamese Network with only the angle encoding and VQC($\mathcal{V}$) blocks. (a) shows the circuit variation with only initial encoding and common $\mathcal{V}$ block. (b) shows a circuit variation with \textbf{data re-uploading} and $\mathcal{V}$ blocks repeated \textbf{N} times.}
    \caption{Quantum siamese circuit architectures. (a) Single circuit evaluation with global cost observable. The final Pauli X measurement on the switch wire yields only the trivial overlap $\langle P|D\rangle$ due to VQC block cancellation. (b) Qiamese circuit with cross-reupload strategy. $N$ represents the number of repetitions with each repetition containing data reupload and VQC blocks.}
    \label{fig:naive_qiamese}
    % \vspace{-4mm}
\end{figure}

% \begin{figure}[t][h]
%     \centering
%     \includegraphics[width=0.9\linewidth]{images/circuits/tq c2.png}
%     \caption{Caption}
%     \label{fig:tq_c2}
% \end{figure}

% A very important factor determining the expressivity of the hybrid model is the dimension of the final classical embedding obtained from the classical encoders. In the SOTA classical models, this dimension is usually $\geq 64$. This poses a significant problem for the hybrid model as t

The computational resources available at the time restricts the quantum circuit simulation to a maximum of $13$ qubits. This proves to be a bottleneck for the hybrid model, compromising the effectiveness of the model. To study this congestion and mitigate its effect on the model performance, we study two settings. \textbf{First}, reduce the size of the classical embeddings from the high dimension to a much lower manageable dimension using a shallow classical FFN. \textbf{Second}, train the classical encoder model with final output layer dimension being the low dimension of the input of the quantum circuit.

\subsection{Quantum Siamese Architecture}
The core quantum circuit architecture proposed here is based on the switch-multiplexed quantum siamese design introduced in Qiamese~\cite{qiamese-paper}. The switch qubit encodes both input channels simultaneously as $|\psi\rangle = \frac{1}{\sqrt{2}}(\vert0\rangle_s\vert A\rangle + \vert1\rangle_s\vert B\rangle)$, enabling a single VQC to process both channels in superposition. Our work extends this architecture with local cost observable circuits and a weighted cost aggregation circuit, described in Sections~\ref{sec:local_circ} and~\ref{sec:agg_circ}.

\vspace{-0.3cm}
\begin{figure}[h]
    \centering
    \includegraphics[width=1\linewidth]{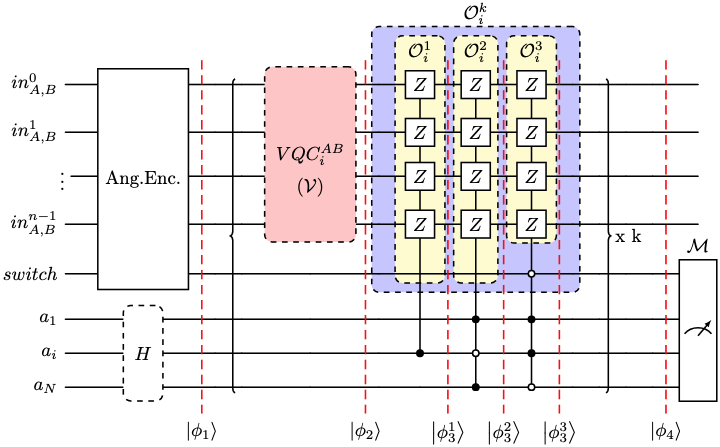}
    \caption{Proposed method of \textbf{local cost observable block} $\mathcal{O}^k$ integrated with the Qiamese circuit. Three types of local observable blocks: $\mathcal{O}^1$ is a single-control observable block on ancilla wires. $\mathcal{O}^2$ is a similar block with more control wires which allows more efficient use of the ancilla wires. $\mathcal{O}^3$ adds another control on $switch$ wire. In this example, the observable block $Z^{\bigotimes n}$ is used for intermediate overlap calculation. $k$ represents the number of repetitions and local cost measurement for each repetition.}
    \label{fig:tq_c1}
\end{figure}
\vspace{-0.2cm}

\subsection{Local Cost Circuits}
\label{sec:local_circ}
Unlike the work done in the Qiamese paper, we attempt to measure the overlap between the feature embeddings after the intermediate VQC blocks as well. This was not possible in the naive final measurement of the qiamese circuit. A circuit version which outputs the whole overlap term as a single value can be seen in Fig.~\ref{fig:naive_qiamese}.

% \begin{figure}[t]
%     \centering
%     \includegraphics[width=0.9\linewidth]{images/circuits/angular encoding no interaction no ancilla no reupload.png}
%     \caption{Caption}
%     \label{fig:naive_qiamese}
% \end{figure}

The statevector of the system in Fig.~\ref{fig:naive_qiamese} at initialisation and at the point $\vert\phi_1\rangle$ can be written as in eq.~\ref{eq:eq1}, upto a global term.

% \vspace{-0.5cm}
\begin{equation}
    \vert\phi_0\rangle = \overbrace{\vert0\rangle}^{switch}\otimes\overbrace{\vert00..0\rangle}^{in}
    \label{eq:eq1},\  
    \vert\phi_1\rangle = \vert0\rangle\vert P\rangle + \vert1\rangle\vert D\rangle
    % \label{eq:eq2}
\end{equation}

% \begin{equation}
%     \vert\phi_1\rangle = \vert0\rangle\vert P\rangle + \vert1\rangle\vert D\rangle
%     \label{eq:eq2}
% \end{equation}

% After applying $k$ VQC blocks on the encoded data channels, the state of the system at the point $\vert\phi_1\rangle$ can be written as in eq.~\ref{eq:eq3}.
After applying $k$ VQC blocks on the encoded data channels, the state of the system at the point $\vert\phi_2\rangle$ can be written as:

% \vspace{-0.5cm}
\begin{align}
    \vert\phi_2\rangle &= \vert0\rangle\prod_{i=k}^{1}\mathcal{V}_i^{AB}\vert P\rangle + \vert1\rangle\prod_{i=k}^{1}\mathcal{V}_i^{AB}\vert D\rangle = \vert0\rangle\vert P_k\rangle + \vert1\rangle\vert D_k\rangle \nonumber
    % \label{eq:eq3}
\end{align}

Here, $\mathcal{V}_i^{AB}$ represents the $i$th VQC block applied on the data channels. $\vert P_k\rangle$ and $\vert D_k\rangle$ represent the data vectors for the protein and drug channels after all the VQC block operations. The term of interest is the overlap between the final embeddings which gives us the required distance $\langle P_k\vert D_k\rangle$. This can be done by using the final Pauli X measurement on the $switch$ wire. This gives us the real part of the required overlap. However, when we expand the overlap term, we get:

% \vspace{-0.5cm}
\begin{align}
    \langle P_k\vert D_k\rangle &= \langle P\vert \left(\prod_{i=k-1}^{1}\mathcal{V}_i^{AB}\right)^\dagger\cancelto{I}{{\mathcal{V}_k^{AB}}^\dagger\mathcal{V}_k^{AB}}\ \ \ \prod_{i=k-1}^{1}\mathcal{V}_i^{AB}\vert D\rangle \nonumber\\
    &= \langle P\vert \left(\prod_{i=k-1}^{1}\mathcal{V}_i^{AB}\right)^\dagger\prod_{i=k-1}^{1}\mathcal{V}_i^{AB}\vert D\rangle = \langle P\vert D\rangle \label{eq:raw_term}
\end{align}
% \vspace{-0.5cm}

This continuous cancellation of the VQC blocks, just returns the trivial overlap between the channel embeddings from the classical encoders. This leads to loss of any information from the VQC operations. To get the distance between the final embeddings, the required measurement can be done by using the observable $\mathcal{O} = X\otimes Z\otimes...\otimes Z$. That leads to the final overlap term of $\langle P_k\vert\mathcal{O}\vert D_k\rangle$. The Qiamese work focuses on returning the final quantum features with respect to each of the data wires using the set of observables $\mathcal{O}_i = X\otimes I\otimes...\otimes Z_i$ where $i$ represents the index of the data wire. This list of expectation values of the quantum features with respect to each of the data wires, $\{\langle P_k\vert\mathcal{O}_i\vert D_k\rangle\}_{i\in in}$ is then given to a shallow classical head to predict the final label. We do the required ablation studies for the post-quantum classical head to determine which part is doing the dominant contribution for the final class label prediction.

In our work, we propose versions of circuits to take into account the local costs as well. We define the local costs as the distance or the overlap between the quantum feature embeddings after some of the intermediate VQC blocks. Motivation behind using these local cost terms as well, is to enrich the loss signal instead of the single final overlap term. Our hypothesis is that for a given class label, the local overlap cost term after each of the VQC blocks should support the final overlap term for the final label prediction. The naive methods to calculate these terms require a very high number of multi-controlled single and two-qubit gates which is not practical in terms of the gate errors on today's NISQ devices. This issue is solved by our \textbf{local cost observable circuit}. The required local cost term after the $n$th VQC block can be written as:

% \begin{align}
%     \langle\mathcal{O}_n\rangle &= \langle P\vert\left(\mathcal{V}_1...\mathcal{V}_n\right)^\dagger\mathcal{O}_n\mathcal{V}_n...\mathcal{V}_1\vert D\rangle
% \end{align}

\vspace{-0.5cm}
\begin{align}
    \langle\mathcal{O}_n\rangle &= \langle P\vert\left(\mathcal{V}_n...\mathcal{V}_1\right)^\dagger\mathcal{O}_n\mathcal{V}_n...\mathcal{V}_1\vert D\rangle \\
    &= \langle P\vert\left(\mathcal{V}_n...\mathcal{V}_1\right)^\dagger\left(\mathcal{V}_k...\mathcal{V}_{n+1}\right)^\dagger\mathcal{V}_k...\mathcal{V}_{n+1}\mathcal{O}_n\mathcal{V}_n...\mathcal{V}_1\vert D\rangle \nonumber
\end{align}

Here $\mathcal{O}_n$ represents the local cost observable for the local cost. As an example, $\mathcal{O}_n$ can be $Z\otimes...\otimes Z$ in the form of multi-control $Z$ gates with control on the ancilla and switch wires and the gate applied on the data wires.

% For getting the required local cost terms, we use the following result:

% \begin{align}
%     \langle\mathcal{O}_n\rangle &= \langle P\vert\left(\mathcal{V}_n...\mathcal{V}_1\right)^\dagger\mathcal{O}_n\mathcal{V}_n...\mathcal{V}_1\vert D\rangle \\
%     &= \langle P\vert\left(\mathcal{V}_n...\mathcal{V}_1\right)^\dagger\left(\mathcal{V}_k...\mathcal{V}_{n+1}\right)^\dagger\mathcal{V}_k...\mathcal{V}_{n+1}\mathcal{O}_n\mathcal{V}_n...\mathcal{V}_1\vert D\rangle \nonumber
% \end{align}

This result helps us realise that we can obtain the required local cost term without the need of using multi-controlled VQC blocks. In our proposed local cost circuit, we obtain this term using multi-controlled local observable block. Different variations of these local observable blocks can be seen in Fig.~\ref{fig:tq_c1}.

% \begin{figure}[t][h]
%     \centering
%     \includegraphics[width=1\linewidth]{images/circuits/tq qc_full_f.png}
%     \caption{Proposed method of \textbf{local cost observable block} $\mathcal{O}^k$ integrated with the Qiamese circuit. We propose three types of local observable blocks: $\mathcal{O}^1$ is a single-control observable block on ancilla wires. $\mathcal{O}^2$ is a similar block with more control wires which allows more efficient use of the ancilla wires. $\mathcal{O}^3$ adds another control on $switch$ wire. In this example, the observable block $Z^{\bigotimes n}$ is used for intermediate overlap calculation. $k$ represents the number of repetitions and local cost measurement for each repetition.}
%     \label{fig:tq_c1}
% \end{figure}

Out of the three variations of the local observable blocks, we mainly focus on the $\mathcal{O}^3$ observable block in terms of the results presented. The intuition for the design of this block can be built from understanding the designs for the $\mathcal{O}^1$ and $\mathcal{O}^2$ blocks. We consider an example circuit with $2$ ancilla wires. The statevector of the system at point $\vert\phi_2\rangle$, after the $i^\text{th}$ VQC block ($\mathcal{V}_i$) is operated, for observable type $f$, can be written as $\vert\phi_2^f\rangle_i$ where $f \in \{1, 2, 3\}$. Considering this, state $\vert\phi_2^i\rangle$ can be written as in eq.~\ref{eq:obsv_types}.

\vspace{-0.5cm}
\begin{align}
    \vert\phi_2^1\rangle &= \mathcal{V}_1\sum_{i\in\{0, 1\}^2}^{}\vert i\rangle\vert0P\rangle + \mathcal{V}_1\sum_{i\in\{0, 1\}^2}^{}\vert i\rangle\vert1D\rangle \label{eq:obsv_types}
\end{align}

\subsubsection{Type $\mathcal{O}^1$ and $\mathcal{O}^2$}
Type $\mathcal{O}^1$ and $\mathcal{O}^2$ local cost observable blocks operate on the input wires with single and multiple controls on the ancilla wires. When these blocks are applied on the input wires, with their respective controls on the ancilla wires, we get the states $\vert\phi_3^1\rangle_1$ and $\vert\phi_3^2\rangle_1$ respectively. From these statevectors, we can see the effect of multiple VQC block operations and observable blocks in eqs. for $\vert\phi_3^1\rangle_2$ and $\vert\phi_3^2\rangle_4$ respectively. However, we can see that some terms would lead to the residual or irrelevant terms when the final measurement on the $switch$ wire is done. Between these observable blocks, with extra controls for the observable blocks, the $\mathcal{O}^2$ design needs $\lceil log_2(k)\rceil$ ancilla and $\lceil log_2(k)\rceil + in + 1$ total wires for $k$ number of local observable blocks, as compared to $k$ ancilla and $k + in + 1$ total wires for the $\mathcal{O}^1$ design. Using this intuition, we now describe the $\mathcal{O}^3$ design in detail.

\vspace{-0.5cm}
\begin{align}
    \vert\phi_3^1\rangle_2 &= \mathcal{V}_2\mathcal{V}_1\vert000P\rangle + \mathcal{V}_2\mathcal{V}_1\vert001D\rangle \label{eq:o1_ex_final_f}\\ &+ \mathcal{V}_2\mathcal{O}_1\mathcal{V}_1\vert010P\rangle + \mathcal{V}_2\mathcal{O}_1\mathcal{V}_1\vert011D\rangle \label{eq:o1_ex_final_t1}\\
    &+ \mathcal{O}_2\mathcal{V}_2\mathcal{V}_1\vert100P\rangle + \mathcal{O}_2\mathcal{V}_2\mathcal{V}_1\vert101D\rangle \label{eq:o1_ex_final_t2}\\ &+ \mathcal{O}_2\mathcal{V}_2\mathcal{O}_1\mathcal{V}_1\vert110P\rangle + \mathcal{O}_2\mathcal{V}_2\mathcal{O}_1\mathcal{V}_1\vert111D\rangle \label{eq:o1_ex_final}
\end{align}
\vspace{-0.5cm}

\vspace{-0.5cm}
\begin{align}
    \vert\phi_3^2\rangle_4 &= \mathcal{V}_4\mathcal{V}_3\mathcal{V}_2\mathcal{O}_1\mathcal{V}_1\vert000P\rangle + \mathcal{V}_4\mathcal{V}_3\mathcal{V}_2\mathcal{O}_1\mathcal{V}_1\vert001D\rangle \\ &+
    \mathcal{V}_4\mathcal{V}_3\mathcal{O}_2\mathcal{V}_2\mathcal{V}_1\vert010P\rangle + \mathcal{V}_4\mathcal{V}_3\mathcal{O}_2\mathcal{V}_2\mathcal{V}_1\vert011D\rangle \\ &+
    \mathcal{V}_4\mathcal{O}_3\mathcal{V}_3\mathcal{V}_2\mathcal{V}_1\vert100P\rangle + \mathcal{V}_4\mathcal{O}_3\mathcal{V}_3\mathcal{V}_2\mathcal{V}_1\vert101D\rangle \\ &+
    \mathcal{O}_4\mathcal{V}_4\mathcal{V}_3\mathcal{V}_2\mathcal{V}_1\vert110P\rangle + \mathcal{O}_4\mathcal{V}_4\mathcal{V}_3\mathcal{V}_2\mathcal{V}_1\vert111D\rangle \label{eq:o2_obsv_final}
\end{align}

\subsubsection{Type $\mathcal{O}^3$}
Type $\mathcal{O}^3$ cost observable block operates on the input wires with multiple controls on the ancilla and $switch$ wires. This block design can be considered as a further modification of the $\mathcal{O}^2$ block. This block has an extra control on the $switch$ wire with the control value being $0$. This control value can also be $1$ as it would not affect the final overlap term. The $\mathcal{O}^3$ observable block also require $\lceil log_2(k)\rceil$ ancilla wires, which helps for efficient circuit design. With now a control on the $switch$ wire as well, the observable block gets applied on only one of the data channels. We get the final possible state:

\vspace{-0.5cm}
\begin{align}
    \vert\phi_3^3\rangle_4 &= \mathcal{V}_4\mathcal{V}_3\mathcal{V}_2\mathcal{O}_1\mathcal{V}_1\vert000P\rangle + \mathcal{V}_4\mathcal{V}_3\mathcal{V}_2\mathcal{V}_1\vert001D\rangle \\ &+
    \mathcal{V}_4\mathcal{V}_3\mathcal{O}_2\mathcal{V}_2\mathcal{V}_1\vert010P\rangle + \mathcal{V}_4\mathcal{V}_3\mathcal{V}_2\mathcal{V}_1\vert011D\rangle \\ &+
    \mathcal{V}_4\mathcal{O}_3\mathcal{V}_3\mathcal{V}_2\mathcal{V}_1\vert100P\rangle + \mathcal{V}_4\mathcal{V}_3\mathcal{V}_2\mathcal{V}_1\vert101D\rangle \\ &+
    \mathcal{O}_4\mathcal{V}_4\mathcal{V}_3\mathcal{V}_2\mathcal{V}_1\vert110P\rangle + \mathcal{V}_4\mathcal{V}_3\mathcal{V}_2\mathcal{V}_1\vert111D\rangle \label{eq:o3_obsv_final}
\end{align}

This extra control on the $switch$ wire solves the problem of the local cost terms getting cancelled on final measurement. In this case, when the final X measurement on the $switch$ wire is done, we get the required terms of the form $\langle P\vert\mathcal{V}^\dagger_{1...i}\mathcal{O}_i\mathcal{V}_{i...1}\vert D\rangle$. However, we still have the problem of residual terms like the raw overlap term $\langle P\vert D\rangle$ for the case of $i < 2^N$ or $i < 4$ in this case. In this design as well, the total number of wires required would be $\lceil log_2(k)\rceil + in + 1$. To fix the issue of the residual term, we propose a novel \textbf{aggregation circuit} in section~\ref{sec:agg_circ}.

\begin{figure}[t]
    \centering
    \includegraphics[width=0.8\linewidth]{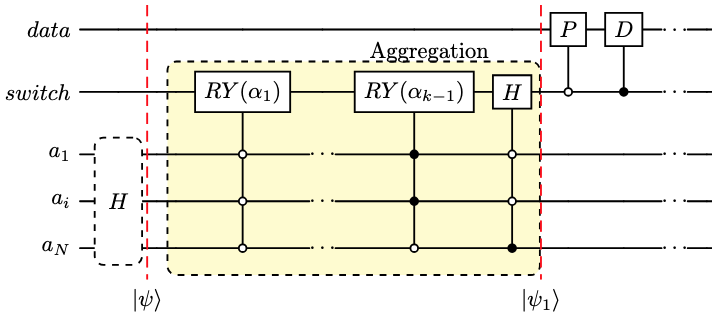}
    \caption{Weighted cost aggregation circuit with ancilla wires $a_1 \ldots a_N$ initialized in equal superposition. Multi-controlled $RY(\alpha_i)$ and Hadamard gates on the switch wire prepare the weighted state $|\psi_1\rangle$, encoding the contribution of each local cost term $\langle\mathcal{O}_i\rangle$ with weight $\lambda_i = \sin(\alpha_i)$. The hyperparameters $\lambda_i$ decide the weight of the first $k-1$ local cost terms.}
    \label{fig:tq_c3}
    % \vspace{-0.2cm}
\end{figure}
% \vspace{-0.5cm}

% \subsection{Cost Selection Block ($\mathcal{C}$)}

\subsection{Aggregation Circuit}
\label{sec:agg_circ}
To construct the complete loss signal which includes all the local cost function values along with the global cost value, the same circuit needs to be run multiple times for each of the local cost terms. This proves to be very expensive for both simulating the circuit and for implementing the circuit on real quantum hardware. Our proposed circuit in Fig.~\ref{fig:tq_c3}, avoids these expensive multiple circuit runs. The main design behind the aggregation circuit is preparing the $switch$ qubit into the required weighted arrangement before encoding any data and applying any VQC operations. This preparation contributes to the required weighted sum when taken the final measurement.

We start by considering only the ancilla wires $a_1$ ... $a_N$ in equal superposition. This is represented by the state $\vert\psi\rangle$ in eq.~\ref{eq:eq_agg} and in Fig.~\ref{fig:tq_c3}.

\vspace{-0.5cm}
\begin{align}
    \vert\psi\rangle &= (\vert00\rangle + \vert01\rangle + \vert10\rangle + \vert11\rangle)\vert0\rangle\vert0...0\rangle \label{eq:eq_agg}
\end{align}

\vspace{-0.5cm}
\begin{align}
    Agg.Gadg.\vert\psi\rangle &= cos(\alpha_1/2)\vert000\rangle + \sin(\alpha_1/2)\vert001\rangle \label{eq:eq_agg_app}\\ 
    &+ cos(\alpha_2/2)\vert010\rangle + \sin(\alpha_2/2)\vert011\rangle\nonumber \\ 
    &+ \frac{1}{\sqrt{2}}\vert100\rangle + \frac{1}{\sqrt{2}}\vert101\rangle\nonumber + \vert110\rangle = \vert\psi_1\rangle
\end{align}

The \textbf{aggregation block operation} contains multi-controlled RY gates on the $switch$ wire with controls on the ancilla wires. The parameters for the corresponding multi-control rotation gates, $\alpha_i$, are not part of the trainable parameters of the circuit and instead act as hyperparameters. However, these parameters for weighted contribution are required only for the local cost terms and not for the final observable block. The final observable block corresponds to the global cost term which is the main component of the loss signal. To ensure this, the parameters are used only for the $k-1$ blocks. For the last observable block, the multi-controlled Hadamard gate is used instead. The control sequence for these multi-control gates is the same one used for the corresponding local cost term. As an example, for the first local cost observable block $\mathcal{O}_1$, if the control sequence is $00...0$, then the control sequence for the corresponding multi-control rotation gate with weight parameter $\alpha_1$ will also be the same. In our proposed aggregation circuit, we implement the local cost observable block in a way which requires the least amount of ancilla wires as possible. This is possible with $N = \lceil log_2k\rceil$.

\vspace{-0.5cm}
\begin{align}
    \vert\phi_4^{Agg.}\rangle 
    &= cos(\frac{\alpha_1}{2})\mathcal{V}_3\mathcal{V}_2\mathcal{V}_1\vert000P\rangle + \sin(\frac{\alpha_1}{2})\mathcal{V}_3\mathcal{V}_2\mathcal{O}_1\mathcal{V}_1\vert001D\rangle \nonumber \\ 
    &+ cos(\frac{\alpha_2}{2})\mathcal{V}_3\mathcal{V}_2\mathcal{V}_1\vert010P\rangle + \sin(\frac{\alpha_2}{2})\mathcal{V}_3\mathcal{O}_2\mathcal{V}_2\mathcal{V}_1\vert011D\rangle \nonumber\\ 
    &+ \frac{1}{\sqrt{2}}\mathcal{V}_3\mathcal{V}_2\mathcal{V}_1\vert100P\rangle + \frac{1}{\sqrt{2}}\mathcal{O}_3\mathcal{V}_3\mathcal{V}_2\mathcal{V}_1\vert101D\rangle \nonumber\\ 
    &+ \mathcal{V}_3\mathcal{V}_2\mathcal{V}_1\vert110P\rangle \label{eq:full_final_agg_state}
\end{align}

% \vspace{-0.5cm}
% \begin{align}
%     \langle\phi_4^{Agg.}\rangle^X_{switch} &= \sin(\alpha_1)/2\langle P\mathcal{V}_1^\dagger\mathcal{V}_2^\dagger\mathcal{V}_3^\dagger\mathcal{V}_3\mathcal{V}_2\mathcal{O}_1\mathcal{V}_1D\rangle \\
%     &+ \sin(\alpha_2)/2\langle P\mathcal{V}_1^\dagger\mathcal{V}_2^\dagger\mathcal{V}_3^\dagger\mathcal{V}_3\mathcal{O}_2\mathcal{V}_2\mathcal{V}_1D\rangle \\
%     &+ (1/2)\langle P\mathcal{V}_1^\dagger\mathcal{V}_2^\dagger\mathcal{V}_3^\dagger\mathcal{O}_3\mathcal{V}_3\mathcal{V}_2\mathcal{V}_1D\rangle \\
%     &+ \langle P\mathcal{V}_1^\dagger\mathcal{V}_2^\dagger\mathcal{V}_3^\dagger\mathcal{V}_3\mathcal{V}_2\mathcal{V}_1D\rangle\cancelto{0}{\langle110\vert111\rangle} \label{eq:eq_no_residual}\\
%     &= \sin(\alpha_1)/2\langle P\mathcal{V}_1^\dagger\mathcal{O}_1\mathcal{V}_1D\rangle \\
%     &+ \sin(\alpha_2)/2\langle P\mathcal{V}_1^\dagger\mathcal{V}_2^\dagger\mathcal{O}_2\mathcal{V}_2\mathcal{V}_1D\rangle \\
%     &+ (1/2)\langle P\mathcal{V}_1^\dagger\mathcal{V}_2^\dagger\mathcal{V}_3^\dagger\mathcal{O}_3\mathcal{V}_3\mathcal{V}_2\mathcal{V}_1D\rangle \\
%     &= \boxed{\frac{\sin(\alpha_1)}{2}\langle\mathcal{O}_1\rangle + \frac{\sin(\alpha_2)}{2}\langle\mathcal{O}_2\rangle + \frac{1}{2}\langle\mathcal{O}_3\rangle} \label{eq:final_cost_term} \\
%     &\sim \boxed{\sin(\alpha_1)\langle\mathcal{O}_1\rangle + \sin(\alpha_2)\langle\mathcal{O}_2\rangle + \langle\mathcal{O}_3\rangle} \label{eq:final_cost_term_compensated}
% \end{align}

\vspace{-0.5cm}
\begin{align}
    \langle\phi_4^{Agg.}\rangle^X_{switch} &= \boxed{\frac{\sin(\alpha_1)}{2}\langle\mathcal{O}_1\rangle + \frac{\sin(\alpha_2)}{2}\langle\mathcal{O}_2\rangle + \frac{1}{2}\langle\mathcal{O}_3\rangle} \label{eq:final_cost_term} \\
    &+ \langle P\mathcal{V}_1^\dagger\mathcal{V}_2^\dagger\mathcal{V}_3^\dagger\mathcal{V}_3\mathcal{V}_2\mathcal{V}_1D\rangle\cancelto{0}{\langle110\vert111\rangle} \label{eq:eq_no_residual}\\
    &\sim \boxed{\sin(\alpha_1)\langle\mathcal{O}_1\rangle + \sin(\alpha_2)\langle\mathcal{O}_2\rangle + \langle\mathcal{O}_3\rangle} \label{eq:final_cost_term_compensated}
\end{align}

For simplicity, we consider the case of $k = 3$ VQC blocks and their corresponding local observable blocks $\mathcal{O}_i$ with $N = 2$ ancilla wires. Considering the arrangement in Fig.~\ref{fig:tq_c3}, there will be two corresponding parameters $\alpha_1$ and $\alpha_2$. The control sequences for the three observable blocks $\mathcal{O}_1$, $\mathcal{O}_2$ and $\mathcal{O}_3$ are therefore $001$, $011$ and $101$ respectively. The sequence corresponds to the control values on the wires $a_2$, $a_1$ and $switch$ respectively. With this control sequence, we implement the observable type $\mathcal{O}_i^3$. Although observable type $\mathcal{O}_i^3$ suggests the control value of $0$ for the $switch$ wire, we can have the control value as $1$ as well. This control value determines which channel the observable block is applied on, whether channel $P$ or $D$. This does not change the required value in the final measurement as $\mathcal{O}_i^\dagger = \mathcal{O}_i$. After applying the multi-control rotation gates with the weight parameters on state $\vert\psi\rangle$, we get $\vert\psi_1\rangle$ in eq.~\ref{eq:eq_agg_app}. With the weighted sum state prepared, the rest of the circuit continues, with the repeated VQC and local observable block operations with $k$ repetitions which gives us eq.~\ref{eq:full_final_agg_state}.

The final measurement done on the circuit is \textbf{Pauli X} measurement on the $switch$ wire. Having X measurement on the $switch$ wire performs the overlap across the channels for each of the combinations for the ancilla wire values. This would create the non-zero terms $cos(\frac{\alpha_1}{2})\sin(\frac{\alpha_1}{2})\langle\mathcal{O}_1\rangle\cancelto{1}{\langle 000\vert IIX\vert001\rangle}$, $cos(\frac{\alpha_2}{2})\sin(\frac{\alpha_2}{2})\langle\mathcal{O}_2\rangle$, $\frac{1}{2}\langle\mathcal{O}_3\rangle$. The terms for the local cost terms can be reduced to $\frac{\sin(\alpha_1)}{2}\langle\mathcal{O}_1\rangle$, $\frac{\sin(\alpha_2)}{2}\langle\mathcal{O}_2\rangle$. This reduction comes from the identity $\sin(2\theta) = 2\sin(\theta)cos(\theta)$.

% This would create the following non-zero terms:

% \begin{align}
%     &cos(\frac{\alpha_1}{2})\sin(\frac{\alpha_1}{2})\langle\mathcal{O}_1\rangle\cancelto{1}{\langle 000\vert IIX\vert001\rangle}, \nonumber\\&cos(\frac{\alpha_2}{2})\sin(\frac{\alpha_2}{2})\langle\mathcal{O}_2\rangle, \frac{1}{2}\langle\mathcal{O}_3\rangle \nonumber
% \end{align}

% \begin{align}
%     \frac{\sin(\alpha_1)}{2}\langle\mathcal{O}_1\rangle, \frac{\sin(\alpha_2)}{2}\langle\mathcal{O}_2\rangle \nonumber
% \end{align}

% This reduction comes from the identity:

% \begin{align}
%     \sin(2\theta) = 2\sin(\theta)cos(\theta)
% \end{align}

Following this, the whole state-vector after measurement can be reduced to eq.~\ref{eq:final_cost_term}. The term in eq.~\ref{eq:eq_no_residual} cancels because of the ancilla-switch multi-controlled operations and the final X measurement on the $switch$ wire. This also makes sure that there is no noise from the overlap between the raw classical embeddings obtained from the classical encoders. We now have the final weighted cost signal in eq.~\ref{eq:final_cost_term}, which can be considered as eq.~\ref{eq:final_cost_term_compensated} up to a global term. From this example case, we can generalise the loss signal as in eq.~\ref{eq:gen_tq_weighted_loss}.

\vspace{-0.5cm}
\begin{align}
    L_{TQ} = \sum_{i=1}^{k-1}\sin(\alpha_i)\langle\mathcal{O}_i\rangle + \langle\mathcal{O}_k\rangle = \sum_{i=1}^{k-1}\lambda_i\langle\mathcal{O}_i\rangle + \langle\mathcal{O}_k\rangle \label{eq:gen_tq_weighted_loss}
\end{align}

Here, the $\lambda$s are part of the model's tunable hyperparameters. These determine the weight of the local cost terms. The range of $\lambda$ is $[-1, 1]$ as $\lambda_i = \sin(\alpha_i)$. For the required weight $\lambda_i$, the value of $\alpha_i = sin^{-1}(\lambda_i)$.

The advantage of this circuit is \textbf{first}, we get the required loss signal in a single circuit version run, which is $k - 1$ cheaper than with multiple circuit runs for the local cost terms and \textbf{second}, there is no residual noise of the overlap of raw classical embeddings.

\subsection{Loss Function and Prediction}
The final prediction of the label from the loss function is done by compensating for the normalisation terms of the final inner products of the states. These are then passed to the sigmoid function.

\vspace{-0.5cm}
\begin{equation}
    \hat{y_i} = \sigma(L_{TQ})
\end{equation}

In order to make the predicted interaction probabilities close to the true interaction values, we use the binary cross-entropy loss function as our training objective:

\vspace{-0.5cm}
\begin{equation}
    \mathcal{L}_{BCE}(\hat{y}, y) = -\frac{1}{|\mathcal{D}|}\sum_{i\in\mathcal{D}}^{}\ [y_i\ \text{log}(\hat{y_i})+(1-y_i)\ \text{log}(1-\hat{y_i})] \nonumber\\
    % \label{eq:bce_func}
\end{equation}

where $\mathcal{D}$ is the set of all input pairs in the training set, $y_i \in \mathbb{R}$ is the true interaction value for the $i^{\text{th}}$ input pair and $\hat{y_i}$ is the predicted value. The final label is assigned based on a threshold for $\hat{y_i}$. $label$ is $1$ if $\hat{y_i} > 0.5$, else $label$ is $0$.

% \begin{equation}
%     label = 1 \text{ if } \hat{y_i} > 0.5 \text{ else } 0
% \end{equation}

% \section{Results and Circuit Analysis}

\section{Experiments and Results}

We carry out multiple experiments to monitor the performance of the proposed methods. We report results for the configuration of the hybrid model with the output size $10$ and $2$ ancilla wires. This is the simulation limit we encounter on our device since this configuration contains a total of $13$ wires. Such a low dimension for the output of the classical encoder is clearly a bottleneck and can lead to massive information loss. However, performance comparisons from such preliminary experiments give us reason to explore other prominent bridging techniques such as using a shallow classical MLP layer which takes high dimension classical embeddings and converts them into low dimension embeddings for the quantum circuit's input. We use such a shallow MLP for the transfer learning setting which takes the ResNet50's \textbf{2048} dimensional classical embedding and gives the embeddings with low dimension sizes such as \textbf{10}, through an intermediate layer with \textbf{256} neurons. For our experiments, we consider the local cost observables to be $Z^{\bigotimes n}$ for all the local cost blocks. This is following the standard VQC measurement practice. As a fair comparison with the previous work on quantum siamese network, we report the results from hybrid models with the \textbf{Qiamese} circuit, both with and without a post-quantum classical head. We do ablation studies with the classical head because of the classical head's property to maintain strong gradients through the training process. For the hybrid model with our method, the most basic design would be to have a local cost block for each of the VQC blocks. For this, we try $4$ VQC blocks, with $1, 4, 6$ layers of parameters and CNOT interference gates in the ring arrangement. We also implement models with local cost blocks for every $2$ VQC blocks. We also try different hyperparameter values for $\lambda$ in the proposed aggregation circuit. All the hybrid model training is run with perfect quantum simulations, and the results can be seen in Tables~\ref{table:full_results},~\ref{table:full_results_MedMNIST} and~\ref{table:full_results_MedMNIST_2}.

\vspace{-0.3cm}
\begin{table}[h]
\centering
\caption{Performance comparison of different hybrid model configurations. Testing done on unseen-protein pairs. Noisy rows use depolarizing noise ($p_1{=}0.05$, $p_2{=}0.10$).}
\setlength{\tabcolsep}{3pt}
\renewcommand{\arraystretch}{0.95}
\footnotesize
\begin{tabular}{lcccccc}
\toprule
\textbf{Methods} &
\multicolumn{2}{c}{\textbf{Overall}} &
\multicolumn{2}{c}{\textbf{Seen Prot.}} &
\multicolumn{2}{c}{\textbf{Unseen Prot.}} \\
\cmidrule(lr){2-3} \cmidrule(lr){4-5} \cmidrule(lr){6-7}
 & ACC & AUROC & ACC & AUROC & ACC & AUROC \\
\midrule
\multicolumn{7}{l}{\textbf{Q 10 out, with classical head}} \\
\quad 3B, 6L, CR + L2 & 90.60 & 96.09 & 95.03 & 97.64 & 85.76 & 92.87 \\
\rowcolor{gray!15}
\quad 4B, 6L, CR + L2 & 91.47 & 95.58 & 95.30 & 98.04 & \textbf{87.71} & \textbf{93.11} \\
\quad 8B, 6L, CR + L2 & 91.72 & 96.23 & 95.67 & 97.94 & 86.88 & 92.92 \\
\midrule
\multicolumn{7}{l}{\textbf{Q 10 out, no classical head}} \\
\quad 3B, 6L, CR + L2 & 84.84 & 92.46 & 88.17 & 95.74 & 80.34 & 87.76 \\
\quad 4B, 6L, CR + L2 & 88.44 & 94.32 & 91.74 & 96.73 & 85.96 & \textbf{93.20} \\
\rowcolor{gray!15}
\quad 8B, 6L, CR + L2 & 88.59 & 94.46 & 91.44 & 96.39 & \textbf{86.36} & 92.96 \\
\midrule
\multicolumn{7}{l}{\textbf{Ours Agg. 10 out, 4B, 6L, CR, $\mathcal{O}^3$ + L2}} \\
\quad $\lambda=0.1$ & 89.07 & 94.15 & 91.44 & 96.44 & 87.04 & 92.27 \\
% \quad $\lambda=0.1$ (depol.) & - & - & 92.58 & 97.45 & 87.50 & 91.10 \\ %%
\rowcolor{gray!15}
\quad $\bm{\lambda=0.2}$ & 89.69 & 95.04 & 91.27 & 96.88 & \textbf{88.47} & \textbf{94.00} \\
\rowcolor{gray!15}
\quad $\lambda=0.2$ (depol.) & -- & -- & 91.40 & 96.98 & 87.89 & 94.83 \\
\quad $\lambda=0.4$ & 84.16 & 92.87 & 84.54 & 95.71 & 83.73 & 91.89 \\
% \quad $\lambda=0.4$ (depol.) & - & - & 85.35 & 95.69 & 80.86 & 88.42 \\ %%
\quad $\lambda=0.6$ & 87.07 & 93.54 & 91.80 & 96.18 & 83.05 & 91.44 \\
\midrule
\multicolumn{7}{l}{\textbf{Ours Agg. 10 out, 8B, 6L, CR, $\mathcal{O}^3$ + L2, step\,=\,2}} \\
\quad $\lambda=0.1$ & 89.01 & 94.48 & 91.44 & 96.58 & 87.63 & 93.93 \\
\quad $\lambda=0.2$ & 90.37 & 94.70 & 91.77 & 96.23 & 88.43 & 92.65 \\
% \quad $\lambda=0.2$ (depol.) & - & - & 92.58 & 96.17 & 87.11 & 91.07 \\ %%
\rowcolor{gray!15}
\quad $\bm{\lambda=0.4}$ & 90.24 & 95.17 & 91.10 & 96.78 & \textbf{89.99} & \textbf{94.54} \\
\rowcolor{gray!15}
\quad $\lambda=0.4$ (depol.) & -- & -- & 92.38 & 97.17 & 91.02 & 95.26 \\
\quad $\lambda=0.6$ & 88.71 & 94.48 & 91.94 & 97.12 & 86.76 & 92.73 \\
% \quad $\lambda=0.6$ (depol.) & - & - & 93.16 & 97.82 & 87.30 & 93.15 \\ %%
\bottomrule
\end{tabular}
\label{table:full_results}
\vspace{-0.4cm}
\end{table}

\section{Run Details}

The hybrid model was extensively built using PyTorch. The classical models' design is directly used from the authors' provided code. For the quantum circuit, Tencent's \textbf{TensorCircuit-ng}~\cite{tensorcircuit} was used to integrate the circuit with the pre- and post-quantum classical layers. This integration was done using TensorCircuit's TorchLayer object. The model was trained on a combination of \textbf{NVIDIA T4} and \textbf{NVIDIA A100} GPUs, for a maximum of 100 epochs. We use the \textbf{Adam} optimiser for the model optimisation with the starting learning rate of $1e-3$ and L2 regularisation of $1e-3$. The training is done with an early-stopping of $30$ epochs and the learning rate decreasing by a factor of x$0.5$ for every $10$ epochs without achieving a better model. The training time of the hybrid model depends on the different architectures of the quantum circuit and the number of qubits. To accelerate the training times for faster research, we shifted the quantum part of the model to \textbf{JAX}, thanks to the bridging support by TensorCircuit. For the circuit version with the aggregation circuit, the simulation of the circuit was very expensive and was leading to OOM issues. To solve this, we optimise the quantum circuit using advanced contraction methods such as \textbf{Greedy} and \textbf{KaHyPar} contraction methods provided by the \textbf{cotengra}~\cite{cotengra} library.

\vspace{-0.45cm}
\begin{table}[h]
\centering
\caption{PneumoniaMNIST, 5k/1k/1k train/val/test pairs, 4B, (1,4,6)L, CR, $\mathcal{O}^3$ arrangement. Noisy inference uses IBM FakeSherbrooke.}
\setlength{\tabcolsep}{4pt}
\renewcommand{\arraystretch}{0.95}
\footnotesize
\begin{tabular}{lcccc}
\toprule
\textbf{Methods} &
\multicolumn{2}{c}{\textbf{Validation}} &
\multicolumn{2}{c}{\textbf{Test}} \\
\cmidrule(lr){2-3} \cmidrule(lr){4-5}
 & ACC & AUROC & ACC & AUROC \\
\midrule
\multicolumn{5}{l}{\textbf{Q 10 out, with classical head}} \\
\quad 4B, 1L, CR + L2 & 93.20 & 98.23 & 81.20 & 88.00 \\
\rowcolor{gray!15}
\quad 4B, 4L, CR + L2 & 93.60 & 98.16 & \textbf{81.40} & \textbf{89.06} \\ %%
% \quad 4B, 6L, CR + L2 (c) & 92.30 & 97.78 & 81.70 & 88.49 \\ %%
\quad 4B, 6L, CR + L2 & 92.90 & 98.44 & 80.20 & 88.33 \\ %% (k)
\multicolumn{5}{l}{\textbf{Q 10 out, no classical head}} \\
\rowcolor{gray!15}
\quad 4B, 1L, CR + L2 & 95.50 & 97.13 & \textbf{83.20} & \textbf{91.38} \\
\quad 4B, 4L, CR + L2 & 93.00 & 97.79 & 79.70 & 89.04 \\ %%
% \quad 4B, 6L, CR + L2 (c) & 92.50 & 97.79 & 78.50 & 87.04 \\ %%
\quad 4B, 6L, CR + L2 & 92.00 & 98.16 & 75.00 & 83.68 \\ %% (k)
\midrule
\multicolumn{5}{l}{\textbf{Ours Agg. 10 out, 4B, 1L, CR, $\mathcal{O}^3$ + L2}} \\
% \quad $\lambda=0.2$ & 93.30 & 97.22 & 78.10 & 86.72 \\
\quad $\lambda=0.3$ & 91.80 & 97.77 & 83.60 & \textbf{91.42} \\
\rowcolor{gray!15}
\quad $\bm{\lambda=0.4}$ & 94.10 & 96.51 & \textbf{84.70} & 90.90 \\
\quad $\lambda=0.5$ & \textbf{94.20} & \textbf{98.36} & 82.60 & 90.36 \\
% \quad $\lambda=0.6$ & 92.30 & 98.27 & 77.90 & 86.47 \\
% \multicolumn{5}{l}{\textbf{Ours Agg. 10 out, 4B, 6L, CR, $\mathcal{O}^3$ + L2 (c)}} \\
% \quad $\lambda=0.1$ & 92.60 & 96.98 & 78.40 & 85.22 \\ %%
% \quad $\lambda=0.1,0.2,0.3$ & 94.30 & 97.12 & 82.90 & 89.10 \\ %%
% \quad $\lambda=0.2$ & 93.10 & 96.95 & 80.40 & 88.98 \\ %%
% \quad $\lambda=0.2,0.3,0.4$ & 91.50 & 96.69 & 79.00 & 85.67 \\ %%
% \quad $\lambda=0.3$ & 93.70 & 97.03 & 78.40 & 85.67 \\ %%
% \quad $\lambda=0.4$ & 93.80 & 97.95 & 78.20 & 85.29 \\ %%
% \quad $\lambda=0.5$ & 92.50 & 97.12 & 79.50 & 88.44 \\ %%
% % \quad $\lambda=0.6$ & 92.30 & 98.27 & 77.90 & 86.47 \\ %
\multicolumn{5}{l}{\textbf{Ours Agg. 10 out, 4B, 4L, CR, $\mathcal{O}^3$ + L2}} \\
\quad $\lambda=0.1$ & 93.50 & 96.93 & 80.90 & 88.54 \\ %%
\rowcolor{gray!15}
\quad $\bm{\lambda=0.2}$ & 92.50 & 95.89 & \textbf{85.60} & \textbf{90.85} \\ %%
\quad $\lambda=0.3$ & 94.50 & 97.28 & 80.70 & 87.56 \\ %%
% \quad $\lambda=0.4$ & 92.80 & 96.58 & 82.50 & 88.87 \\ %%
% \quad $\lambda=0.5$ & 92.00 & 97.36 & 80.30 & 88.05 \\ %%
% \quad $\lambda=0.6$ & 94.90 & 97.21 & 80.90 & 89.14 \\ %%
\multicolumn{5}{l}{\textbf{Ours Agg. 10 out, 4B, 6L, CR, $\mathcal{O}^3$ + L2 }} \\ %% (k)
\quad $\lambda=0.1$ & 93.40 & 97.09 & 83.60 & 88.49 \\ %%
\rowcolor{gray!15}
\quad $\bm{\lambda=0.1,0.2,0.3}$ & 93.20 & 97.89 & \textbf{86.80} & \textbf{90.24} \\ %%
\quad $\lambda=0.2$ & 92.40 & 97.12 & 75.80 & 81.76 \\ %%
% \quad $\lambda=0.2,0.3,0.4$ & 92.40 & 97.39 & 74.20 & 76.94 \\ %%
% \quad $\lambda=0.3$ & 92.30 & 96.61 & 86.20 & \textbf{90.62} \\ %%
% \quad $\lambda=0.4$ & 92.80 & 98.15 & 80.60 & 85.86 \\ %%
% \quad $\lambda=0.5$ & 95.40 & 98.03 & 85.30 & 89.48 \\ %%
% \quad $\lambda=0.6$ & 92.30 & 98.27 & 77.90 & 86.47 \\ %
\midrule
\multicolumn{5}{l}{\textbf{Noisy Inference (FakeSherbrooke), 4B, 1L, CR, $\mathcal{O}^3$ + L2}} \\
\quad $\lambda=0.4$ & -- & -- & 81.50 & 86.18 \\
% \multicolumn{5}{l}{\textbf{Noisy Inference (FakeSherbrooke), 4B, 4L, CR, $\mathcal{O}^3$ + L2}} \\
% \quad $\lambda=0.2$ & -- & -- & -.- & -.- \\ %
% \multicolumn{5}{l}{\textbf{Noisy Inference (FakeSherbrooke), 4B, 6L, CR, $\mathcal{O}^3$ + L2}} \\
% \quad $\lambda=0.1,0.2,0.3$ & -- & -- & 54.00 & 55.48 \\ %
\bottomrule
\end{tabular}
\label{table:full_results_MedMNIST}
\vspace{-0.2cm}
\end{table}

\vspace{-0.5cm}
\begin{table}[h]
\centering
\caption{Transpiled circuit properties on IBM Sherbrooke 
(optimization level 3). ECR: native two-qubit gate. 2 ancilla, 10 data wires.}
\begin{tabular}{lcccc}
\toprule
Config & Depth & Total Gates & ECR Gates \\
\midrule
4B, 1L, CR & 7484 & 13078 & 2212 \\
4B, 4L, CR & 8016 & 14585 & 2389 \\
4B, 6L, CR & 8776 & 16262 & 2638 \\
Single $\mathcal{O}^3$ Block & 684 & 1252 & 209 \\ %%
Aggregation Circuit & 183 & 264 & 45 \\ %%
\bottomrule
\end{tabular}
\label{table:circuit_transpiled}
\vspace{-0.4cm}
\end{table}

\section{Noisy Simulations}

\begin{table}[h]
% \vspace{-0.2cm}
\centering
\caption{PneumoniaMNIST, 20k/4k/4k train/val/test pairs, 4B, (1,4,6)L, CR, $\mathcal{O}^3$ arrangement. Noisy inference - IBM FakeSherbrooke.}
\setlength{\tabcolsep}{4pt}
\renewcommand{\arraystretch}{0.95}
\footnotesize
\begin{tabular}{lcccc}
\toprule
\textbf{Methods} &
\multicolumn{2}{c}{\textbf{Validation}} &
\multicolumn{2}{c}{\textbf{Test}} \\
\cmidrule(lr){2-3} \cmidrule(lr){4-5}
 & ACC & AUROC & ACC & AUROC \\
\midrule
\multicolumn{5}{l}{\textbf{Q 10 out, with classical head}} \\
\quad 4B, 1L, CR + L2 & 93.43 & 98.57 & 77.45 & 86.47 \\ %%
\quad 4B, 4L, CR + L2 & 92.35 & 97.39 & 80.23 & 88.56 \\ %%
\rowcolor{gray!15}
\quad 4B, 6L, CR + L2 & 93.27 & 98.18 & \textbf{82.05} & \textbf{89.27} \\
\multicolumn{5}{l}{\textbf{Q 10 out, no classical head}} \\
\rowcolor{gray!15}
\quad 4B, 1L, CR + L2 & 92.77 & 98.03 & \textbf{82.90} & \textbf{89.97} \\ %%
\quad 4B, 4L, CR + L2 & 94.05 & 98.59 & 80.37 & 88.10 \\ %%
\quad 4B, 6L, CR + L2 & 93.15 & 98.22 & 81.05 & 89.96 \\
\midrule
\multicolumn{5}{l}{\textbf{Ours Agg. 10 out, 4B, 1L, CR, $\mathcal{O}^3$ + L2}} \\
% \quad $\lambda=0.1$ & 94.35 & 97.77 & 76.68 & 86.51 \\ %%
\quad $\lambda=0.2$ & 93.93 & 97.82 & 74.18 & 80.45 \\ %%
\rowcolor{gray!15}
\quad $\bm{\lambda=0.3}$ & 95.00 & 98.29 & \textbf{78.87} & \textbf{87.77} \\ %%
\quad $\lambda=0.4$ & 93.17 & 97.92 & 77.10 & 84.88 \\ %%
% \quad $\lambda=0.5$ & 93.63 & 98.13 & 77.82 & 86.18 \\ %%
% \quad $\lambda=0.6$ & 93.15 & 98.25 & 76.52 & 85.57 \\ %%
\multicolumn{5}{l}{\textbf{Ours Agg. 10 out, 4B, 4L, CR, $\mathcal{O}^3$ + L2}} \\
\quad $\lambda=0.1$ & 94.67 & 98.02 & 75.58 & 82.60 \\ %%
\rowcolor{gray!15}
\quad $\bm{\lambda=0.2}$ & 93.97 & 97.48 & \textbf{82.75} & \textbf{90.38} \\ %%
\quad $\lambda=0.3$ & 93.43 & 97.51 & 79.27 & 86.92 \\ %%
% \quad $\lambda=0.4$ & 93.55 & 97.94 & 78.75 & 86.54 \\ %%
% \quad $\lambda=0.5$ & 92.95 & 97.48 & 81.70 & 88.82 \\ %%
% \quad $\lambda=0.6$ & 92.55 & 97.69 & 77.62 & 86.30 \\ %%
\multicolumn{5}{l}{\textbf{Ours Agg. 10 out, 4B, 6L, CR, $\mathcal{O}^3$ + L2}} \\
\quad $\lambda=0.2$ & \textbf{94.60} & \textbf{97.94} & 81.03 & 89.52 \\
% \quad $\lambda=0.3$ & 92.50 & 97.89 & 82.85 & 89.65 \\
% \quad $\lambda=0.4$ & 93.35 & 97.00 & 81.37 & 88.11 \\
\rowcolor{gray!15}
\quad $\bm{\lambda=0.5}$ & 93.05 & 97.64 & \textbf{85.78} & \textbf{91.47} \\
\quad $\lambda=0.6$ & 92.87 & 97.92 & 76.42 & 85.11 \\
\midrule
% \multicolumn{5}{l}{\textbf{Noisy Inference (FakeSherbrooke), 4B, 4L, CR, $\mathcal{O}^3$ + L2}} \\
% \quad $\lambda=0.2$ & -- & -- & -.- & -.- \\ %
\multicolumn{5}{l}{\textbf{Noisy Inference (FakeSherbrooke), 4B, 6L, CR, $\mathcal{O}^3$ + L2}} \\
\quad $\lambda=0.5$ & -- & -- & 62.50 & 62.87 \\
\bottomrule
\end{tabular}
\label{table:full_results_MedMNIST_2}
\vspace{-0.5cm}
\end{table}

All the experiments done and the results obtained are from running the quantum circuit in the hybrid model only in simulations, without any noise. We also report the results from noisy simulations of the proposed circuit with depolarizing noise in Table~\ref{table:full_results}. We try the noise levels of single-qubit error rate \textbf{$p_1 = 0.05$} and two-qubit error rate \textbf{$p_2 = 0.10$}, considering the current hardware, intentionally stress-testing the architecture under NISQ conditions. This noisy simulation is done primarily for the BindingDB dataset runs. We also do noisy simulation for the PneumoniaMNIST dataset using \textbf{Qiskit}'s \textbf{FakeSherbrooke} backend. The comparison results can be seen in Tables~\ref{table:full_results_MedMNIST} and~\ref{table:full_results_MedMNIST_2}. We report that the shallow version of the proposed quantum circuit is robust to the fake device noise in Table~\ref{table:full_results_MedMNIST}. However, for deeper models, the noise heavily affects the model performance (Table~\ref{table:full_results_MedMNIST_2}). Gate counts for the transpiled versions of different circuit configurations, local observable blocks and the aggregation circuit is given in Table~\ref{table:circuit_transpiled}.

% Our method maintains competitive performance under high noise, with the $\lambda{=}0.2$ configuration achieving unseen protein AUROC \textbf{94.83} compared to 94.00 in noiseless simulation, suggesting the aggregation circuit is resilient to gate-level depolarizing errors at current NISQ noise levels. A similar robustness can be seen for $\lambda{=}0.4$ configuration achieving unseen protein AUROC \textbf{95.26} compared to 94.54 in noiseless simulation. For multi-controlled observable gates, noise is applied to all control and target wires. The depolarizing noise is applied after each CNOT gate in the VQC blocks, applied to both control and target qubits. This is considering the current hardware, intentionally stress-testing the architecture under NISQ conditions. The comparison results can be seen in Table~\ref{table:full_results}.

% % \vspace{-0.5cm}

% \vspace{12pt}
% \color{red}
% IEEE conference templates contain guidance text for composing and formatting conference papers. Please ensure that all template text is removed from your conference paper prior to submission to the conference. Failure to remove the template text from your paper may result in your paper not being published.

\end{document}